\pdfoutput=1
\documentclass[conference]{IEEEtran}

\usepackage{cite}
\usepackage{amsmath,amssymb,amsfonts}
\usepackage{graphicx}
\usepackage{booktabs}
\usepackage{xcolor}
\usepackage{url}%

\newcommand{\herm}{{\mathsf H}}
\newcommand{\transp}{{\mathsf T}}
\newcommand{\CN}{\mathcal{C}\mathcal{N}}
\newcommand{\pms}[2]{$#1${\fontsize{6}{7}\selectfont$\pm#2$}}

\usepackage{eso-pic}
\AddToShipoutPictureBG*{\AtPageLowerLeft{\put(\LenToUnit{0.5\paperwidth},\LenToUnit{0.45in}){\makebox(0,0)[c]{\scriptsize This work has been submitted to the IEEE for possible publication. Copyright may be transferred without notice, after which this version may no longer be accessible.}}}}

\begin{document}

\title{Learned Fusion of Per-Pair RF Images for Object Identification in Non-Coherent ISAC Networks}%
\author{\IEEEauthorblockN{Amir Rezaei, Andreas Kortke, Giuseppe Caire}
\IEEEauthorblockA{Technische Universit\"at Berlin, Germany\\
\{amir.rezaei, andreas.kortke, caire\}@tu-berlin.de}}
\maketitle

\begin{abstract}
We consider three-dimensional (3-D) semantic object identification in a wireless network with integrated sensing and communication. The radio units (RUs) sense a field of view with standard orthogonal frequency-division multiplexing frames and one subcarrier set aside for sensing. They share no phase reference, and the coupling between a voxel and a transmit-receive pair depends on the viewing direction and is unknown. We therefore image each pair separately with a standard solver and fuse the per-pair images with a 3-D U-Net. The network outputs, for every voxel, probabilities over the background, the known classes, and an unknown class trained on examples of novel objects. Clustering of the label map gives objects with oriented boxes. At $20$~dBm per RU, the learned fusion finds $95\%$ of the objects with a 3-D box overlap of at least one quarter. A detector that applies the same box extraction to the thresholded mean of the per-pair images finds $38\%$, and to their product $54\%$, even with a threshold tuned per scene. Most of this gain comes from the learned detector. Keeping the pairs as separate channels adds fewer false boxes, better labels, and more rejected novel objects. In a measured office scene not used in training, networks trained on simulated copies of the room find all five objects with their classes and no false object. The classical detector finds three and adds one.
\end{abstract}

\begin{IEEEkeywords}
Integrated sensing and communication, RF imaging, multistatic radar, learned multiview fusion, 3-D semantic segmentation, open-set recognition.
\end{IEEEkeywords}

\section{Introduction}
\label{sec:intro}
Three-dimensional (3-D) reflectivity imaging from a distributed wireless infrastructure builds on multistatic radar~\cite{fishler2006mimo,tagliaferri2024multistatic}, integrated sensing and communication (ISAC)~\cite{liu2022isac,zhang2022jcrs,negosanti2026ofdmisac}, and sparse reconstruction~\cite{tibshirani1996lasso,yuan2006grouplasso}. In the network considered here, the radio units (RUs) of the communication network illuminate and sense a field of view (FoV) with standard orthogonal frequency-division multiplexing (OFDM) frames. One subcarrier is set aside for sensing, and the transmit power of the RUs sets the operating point. Recovering the reflectivity from the transmit-receive (Tx-Rx) pairs of such a network is an underdetermined inverse problem. Sparse reconstruction gives a sharp image at high signal-to-noise ratio (SNR) but degrades as the SNR falls, whereas back-projection (BP) is less sensitive to noise but gives a blurred image.

\begin{figure*}[t]\centering
\includegraphics[width=0.92\textwidth]{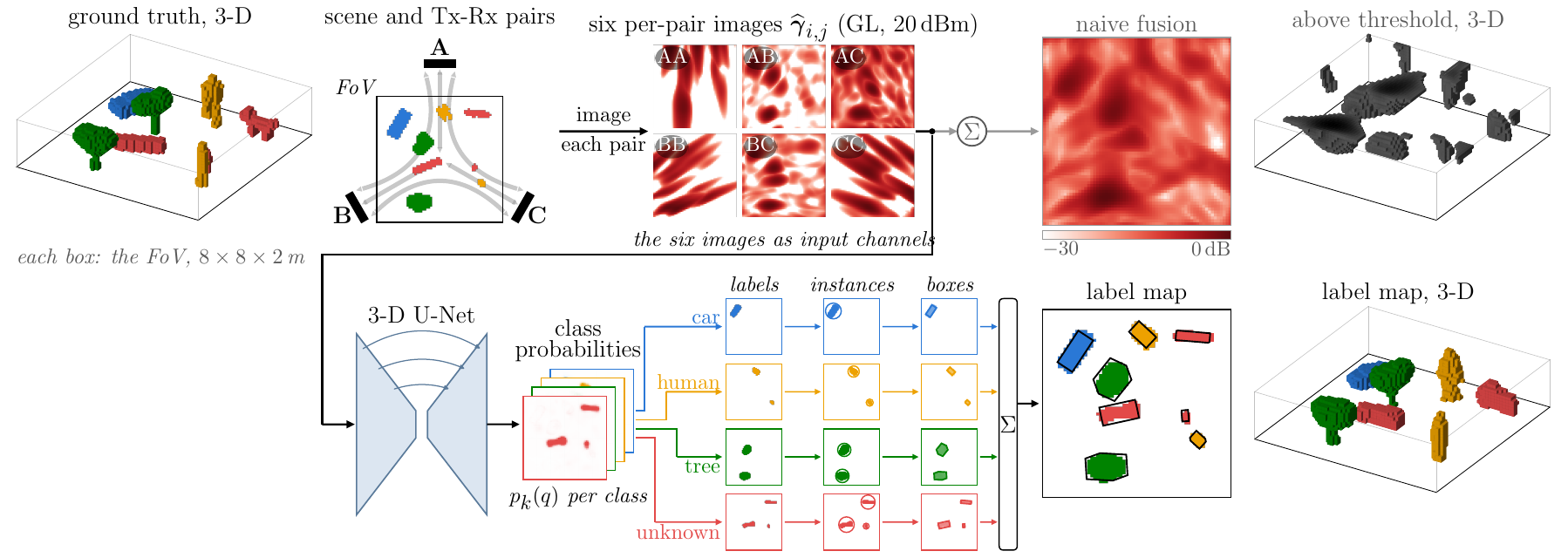}
\caption{The pipeline on the example scene (Sec.~\ref{sec:setup}), GL input at $20$~dBm, one network, RUs drawn closer than they are. Top: the RUs A, B, C, the per-pair images (maximum over the height, dB relative to each peak), and their naive fusion \eqref{eq:naivefusion}. Bottom: the class probabilities of the U-Net, the labels, the instances, and the boxes. The 3-D views show the ground truth, the naive fusion above the threshold of the classical detector (Sec.~\ref{sec:resfusion}), and the label map.}
\label{fig:pipeline}
\end{figure*}

Two facts make the problem harder in a network. First, combining all pairs into one linear-Gaussian model needs phase coherence between the pairs. This is difficult with present wireless technology~\cite{tagliaferri2024multistatic}. Second, the reflectivity of the FoV is \emph{anisotropic}, i.e., it depends on the directions of illumination and observation~\cite{knott2004rcs}. A joint model must therefore also contain a coupling between each voxel and each pair, which is unknown and hard to model.

\textbf{Motivation and contribution.} RF imaging from such a network cannot deliver a high image fidelity, because the array apertures, the bandwidth, and the carrier limit it. The carrier lies, e.g., in the upper mid-band of the forthcoming 6G, i.e., frequency range~3 (FR3) at $7$--$24$~GHz~\cite{kang2024uppermid}. The more useful output is the \emph{semantic content} of the image, i.e., which objects of which class are where, and a network of many RUs could produce it for every FoV it covers at the cost of one subcarrier. This paper therefore proposes an approach to 3-D RF imaging whose goal is not a voxel-by-voxel reconstruction but semantic segmentation, object identification, and bounding boxes (Fig.~\ref{fig:pipeline}). The measurements of every Tx-Rx pair are imaged separately with a standard solver, BP or group LASSO (GL). This avoids both difficulties above: no phase coherence between the RUs is needed, and no model of the coupling. A 3-D U-Net~\cite{cicek2016unet3d} then fuses the per-pair images, which enter as separate input channels instead of being averaged. For every voxel, it outputs probabilities over the classes, which include the \emph{background} and an \emph{unknown} class for objects of classes it was never taught (Sec.~\ref{sec:openset}). The network is a standard one, so the contribution is the system-level result, not the architecture. We show that, at a realistic transmit power, doing the fusion and the semantic segmentation jointly, with a single network on the per-pair images, is far better than a naive fusion followed by object detection: it finds far more objects and fits far better boxes than a threshold on the mean or on the product of the per-pair images. We do not study a joint model that stacks all pairs, since it needs the phase coherence and the coupling model named above.

\textbf{Related work.} BP~\cite{tagliaferri2024multistatic} and sparse reconstruction~\cite{tibshirani1996lasso,yuan2006grouplasso} are the classical tools for multistatic imaging. The closest prior work images each view with a covariance-based method and fuses the views without learning~\cite{gao2026multiview}. We use solvers of lower complexity and learn the fusion jointly with the semantic segmentation of the FoV. ISAC sensing functions range from multistatic parameter estimation~\cite{dehkordi2024nfff} to the imaging of extended targets~\cite{negosanti2026ofdmisac}. Radar semantic segmentation has been studied on the tensors of a single automotive radar~\cite{ouaknine2021mvrss}, which one device processes coherently. We fuse images from RUs that share no phase reference. We also reject objects of classes never seen in training, with an explicit reject class trained on examples of novel objects, as in outlier exposure~\cite{hendrycks2019oe}, rather than with confidence scores~\cite{hendrycks2017baseline}.

\section{System Model}
\label{sec:model}

\subsection{Measurement model}
\label{sec:meas}
We consider a FoV $\Omega\subset\mathbb{R}^3$ quantized into $Q$ cubic voxels of side $\Delta$ with centers $\mathbf{r}_q$. Around it stand $n$ RUs at known positions outside $\Omega$, each with an $N$-element planar array (Fig.~\ref{fig:pipeline}, top left). A time-division protocol has $L$ rounds of $n$ slots, one slot per RU. In the $i$-th slot of round $\ell$, RU $i$ transmits and all RUs receive, RU $i$ itself included (a \emph{monostatic} pair), so one measurement belongs to each ordered pair $(i,j)$. By reciprocity the reverse pair sees the same channel, so we keep one measurement per pair, $i\le j$, $n(n+1)/2$ in all. RU $i$ sends $T$ OFDM symbols on $K$ subcarriers of spacing $\Delta f$ around the carrier $f_0$ of wavelength $\lambda_0$. The sensing signal is a space-time matrix $\mathbf{S}_i\in\mathbb{C}^{N\times T}$ on one subcarrier at the carrier, normalized to unit energy per symbol, $\operatorname{tr}(\mathbf{S}_i\mathbf{S}_i^\herm)/T=1$. The measurement is therefore narrowband, and all spatial resolution comes from the angle diversity of the pairs.

The array response of RU $i$ towards voxel $q$ is $\mathbf{a}_{i,q}\in\mathbb{C}^N$ with elements $\exp(-j2\pi\|\mathbf{s}_{i,m}-\mathbf{r}_q\|/\lambda_0)$, where $\mathbf{s}_{i,m}$ is the position of element $m$.
The Rx response $\mathbf{b}_{j,q}$ is defined in the same way. Let $c_{i,j,q,\ell}$ be the reflectivity of voxel $q$ as seen by pair $(i,j)$ in round $\ell$. The $M=NT$ received samples at Rx $j$, stacked into a vector, are
\begin{equation}
\mathbf{y}_{i,j,\ell}=\mathbf{A}_{i,j}\,\mathbf{c}_{i,j,\ell}+\mathbf{w}_{i,j,\ell},
\label{eq:fwd}
\end{equation}
with noise $\mathbf{w}_{i,j,\ell}\sim\CN(\mathbf{0},\sigma_w^2\mathbf{I})$ and the measurement matrix $\mathbf{A}_{i,j}\in\mathbb{C}^{M\times Q}$, whose $q$-th column is $\sqrt{\beta_{i,j,q}}\,(\mathbf{S}_i^\transp\mathbf{a}_{i,q})\otimes\mathbf{b}_{j,q}$. Here $\beta_{i,j,q}$ is the two-way free-space power gain of the path through voxel $q$. Stacking the rounds gives $\mathbf{Y}_{i,j}=\mathbf{A}_{i,j}\mathbf{C}_{i,j}+\mathbf{W}_{i,j}$ with $\mathbf{C}_{i,j}=[\mathbf{c}_{i,j,1},\dots,\mathbf{c}_{i,j,L}]$. The matrix $\mathbf{A}_{i,j}$ depends on the geometry alone. The anisotropic reflection sits in the unknown $\mathbf{C}_{i,j}$. The model assumes single bounces inside $\Omega$. Scatterers outside $\Omega$ are left to future work.

\subsection{Directivity and fading}
\label{sec:fading}
A voxel does not reflect alike in every direction. We attach to voxel $q$ a reflectivity $c_q$ and a surface normal $\mathbf{n}_q$, and we model the reflectivity seen by pair $(i,j)$ as
\begin{align}
c_{i,j,q,\ell}&=\varepsilon_{i,j,q}\,g_{i,j,q,\ell}\,c_q,\nonumber\\
\varepsilon_{i,j,q}&=v_{i,q}v_{j,q}(\cos\theta_{i,q})_{+}(\cos\theta_{j,q})_{+}.
\label{eq:eps}
\end{align}
The visibilities $v_{i,q},v_{j,q}\in\{0,1\}$ are ray-traced, $\theta_{i,q}$ is the angle between the direction to RU $i$ and $\mathbf{n}_q$, and $(\cdot)_+$ zeroes the back-faces. The \emph{directivity} $\varepsilon_{i,j,q}\in[0,1]$ is the strength with which pair $(i,j)$ couples to voxel $q$. This Lambert-like model approximates the directional dependence of RF scattering, but it does not capture specular reflections from electrically smooth surfaces~\cite{knott2004rcs}. The factor $g_{i,j,q,\ell}\sim\CN(0,1)$ models the many sub-voxel paths of a voxel a few wavelengths wide, i.e., Rayleigh fading as in the Swerling-II model~\cite{swerling1960models}. It is constant within a slot and independent across rounds, as for scatterers that move by a fraction of a wavelength between rounds, e.g., people, foliage, or vehicles. For a static object the rounds average only the noise. Pair $(i,j)$ then images the \emph{strength} $\gamma_{i,j,q}=\mathbb{E}|c_{i,j,q,\ell}|^2=\varepsilon_{i,j,q}^2|c_q|^2$, which differs from pair to pair.
Under \eqref{eq:eps}, a face turned away from RU $i$ is dark in every pair that contains RU $i$. Different pairs therefore see different parts of an object, which the fusion has to combine.

\subsection{SNR and link budget}
\label{sec:oppoint}
We define the per-element reference SNR
\begin{equation}
\rho=\beta_{\max}\frac{E_s}{N_0}=\beta_{\max}\frac{P_{\rm tx}}{WN_0},
\label{eq:rho}
\end{equation}
with $P_{\rm tx}$ the total transmit power of an RU, $W=K\Delta f$ the bandwidth, $E_s=P_{\rm tx}/W$ the energy per resource element, and $\beta_{\max}$ the largest two-way gain in $\Omega$. Since the sensing signal of \eqref{eq:fwd} has unit energy per symbol, the noise variance there is $\sigma_w^2=N_0/E_s=\beta_{\max}/\rho$. Thus $\rho$ is the SNR of one element-to-element sample of a unit reference scatterer at the best-placed voxel, before any processing gain (the matched filter over the $M$ samples of one pair and round alone adds $10\log_{10}M$~dB) and before the many scatterers of an object add up. The power is spread evenly over the $K$ subcarriers, so the sensing subcarrier radiates $P_{\rm tx}/K$, and $K$ cancels in $\rho$.

The radar equation~\cite{skolnik2001} relates $\rho$ to $P_{\rm tx}$. With isotropic elements, a receiver noise figure $N_{\rm F}$, a reference patch $\sigma_{\rm ref}$ of one squared wavelength, and the distance $d$ of the voxel nearest to an RU,
\begin{align}
\rho_{\rm dB}={}&P_{\rm tx}[{\rm dBm}]+\sigma_{\rm ref}[{\rm dBsm}]+10\log_{10}\tfrac{\lambda_0^2}{(4\pi)^3d^4W}\nonumber\\
&-k_{\rm B}T_0[{\rm dBm/Hz}]-N_{\rm F},
\label{eq:linkbudget}
\end{align}
with $k_{\rm B}T_0=-174$~dBm/Hz the thermal noise density. The values of this paper follow in Sec.~\ref{sec:refset}.

\subsection{Reference setting}
\label{sec:refset}
All numerical results of this paper refer to one setting. Three RUs stand evenly spaced on a ring of $20$~m radius around the FoV at a height of $15$~m, with their boresights at the FoV center (Fig.~\ref{fig:pipeline}, top left). Their arrangement is symmetric about a vertical plane through the FoV center. Each RU has a uniform planar array (UPA) of $N=16\times8=128$ elements, $16$ horizontal and $8$ vertical, at one-wavelength spacing. The FoV is a square box of $8$~m side and $2$~m height, with voxels of side $\Delta=12.5$~cm, four wavelengths. The carrier is $9.59$~GHz, the bandwidth is $W=100$~MHz at a subcarrier spacing of $30$~kHz, and each RU sends $T=128$ OFDM symbols per slot, so that $M=NT=16\,384$ and the matched filter of one pair and round adds $42$~dB. The protocol has $L=8$ rounds.

With these values, a noise figure of $N_{\rm F}=7$~dB, and $d=19.7$~m, the link budget \eqref{eq:linkbudget} gives $\rho_{\rm dB}=P_{\rm tx}[{\rm dBm}]-57.9$. Hence $20$~dBm per RU gives $\rho=-38$~dB, and ``at $20$~dBm'' refers to this value below.
We take $20$--$30$~dBm as the \emph{realistic operating band}. A local-area base station of frequency range~1 (FR1, since FR3 has no base-station class yet) with an antenna array may radiate up to $33$~dBm of total radiated power~\cite{3gpp38104}, and the link budget takes the elements as isotropic. All conclusions refer to this band, with the headline numbers at its lower edge.

\subsection{What sensing requires from the network}
\label{sec:isac}
In spectrum, sensing costs the network one subcarrier. One map takes the $L$ rounds, i.e., $nLT$ OFDM symbols, or at least $0.1$~s in the reference setting. While RU $i$ transmits, the other RUs listen on the sensing subcarrier and, if they transmit on the other subcarriers at the same time, must suppress their own leakage into it, as the monostatic pairs $(i,i)$ must in full, or else the slot costs them airtime. Each pair requires phase stability only within one slot, of duration $T_{\rm slot}\approx T/\Delta f\approx4.3$~ms, slightly more with the cyclic prefix. Since each per-pair strength image is computed by averaging squared magnitudes over the rounds, a constant phase offset in any round does not affect it. A residual frequency offset $\Delta f_{\rm off}$ between the RUs of a bistatic pair causes a phase drift of $2\pi\Delta f_{\rm off}T_{\rm slot}$ within a slot and must therefore be sufficiently small or compensated. Methods for mitigating synchronization errors in asynchronous sensing systems are discussed in~\cite{ni2021uplink}. 

\section{Per-Pair Imaging and Fusion}
\label{sec:method}

\subsection{Per-pair imaging and naive fusion}
\label{sec:solvers}
In this section we drop the pair index and let $\mathbf{D}=\operatorname{diag}(\|\mathbf{A}_{:,q}\|^2)$. BP is the column-normalized matched filter, and the strength estimate is the average squared magnitude over the rounds,
\begin{equation*}
\widehat{\mathbf{C}}^{\rm BP}=\mathbf{D}^{-1/2}\mathbf{A}^\herm\mathbf{Y},\qquad \widehat\gamma_q=\frac1L\sum\nolimits_\ell|\widehat{C}_{q,\ell}|^2.
\end{equation*}

Group LASSO~\cite{yuan2006grouplasso} uses the fact that the occupied voxels are the same in all rounds while only the fading changes. Hence $\mathbf{C}$ is row-sparse,
\begin{equation}
\widehat{\mathbf{C}}^{\rm GL}=\arg\min_{\mathbf{C}}\tfrac12\sum_{\ell=1}^{L}\|\mathbf{Y}_{:,\ell}-\mathbf{A}\mathbf{C}_{:,\ell}\|_2^2+\lambda\sum_q\|\mathbf{C}_{q,:}\|_2,
\label{eq:glasso}
\end{equation}
with the same strength estimate. We set $\lambda=\eta\lambda_{\max}$ with $\lambda_{\max}=\max_q\|(\mathbf{A}^\herm\mathbf{Y})_{q,:}\|_2$ and $\eta=0.05$. We solve \eqref{eq:glasso} with the fast iterative shrinkage-thresholding algorithm (FISTA)~\cite{beck2009fista} and take the iterate after a fixed budget of $30$ iterations. The step size is $1/(1.01L_{\mathbf A})$, where $L_{\mathbf A}$ is the largest eigenvalue of $\mathbf{A}^\herm\mathbf{A}$. The budget is part of the regularization: at this $\eta$, a longer solve is over-sparse on the validation scenes. 

Without learning, the per-pair images are combined by the \emph{naive fusion}
\begin{equation}
\boldsymbol{\gamma}^{\rm naive}=\frac{2}{n(n+1)}\sum_{i\le j}\frac{\widehat{\boldsymbol{\gamma}}_{i,j}}{P_{99}(\widehat{\boldsymbol{\gamma}}_{i,j})},
\label{eq:naivefusion}
\end{equation}
where $P_{99}(\cdot)$ is the 99th percentile of the entries. In the reference setting, the point-spread function of the naive fusion, i.e., its image of one point scatterer, has a $-3$~dB width of about $1.4$~m in both horizontal directions.

\subsection{Learned fusion}
\label{sec:seg}
The naive fusion \eqref{eq:naivefusion} weights every pair alike and forgets which pair saw what. The learned fusion keeps the $n(n+1)/2$ per-pair strength images apart, as the input channels of a 3-D U-Net~\cite{cicek2016unet3d}. The images are log-compressed and standardized jointly over all channels of a scene,
\begin{equation}
\mathbf{x}=\big(\log(1+\widehat{\boldsymbol{\gamma}})-\mu_x\big)/(\sigma_x+\kappa),
\label{eq:input}
\end{equation}
with $\widehat{\boldsymbol{\gamma}}$ the per-pair strength images without the normalization of \eqref{eq:naivefusion}, where $\mu_x$ and $\sigma_x$ are the mean and the standard deviation over all voxels of all channels and $\kappa=10^{-6}$.

The network is a residual U-Net with four resolution levels of $32$ to $256$ channels and about $5.7$ million parameters. For every voxel $q$ it outputs probabilities $p_k(q)$ over the set $\mathcal{Y}$ of classes, i.e., the background, the known classes, and the unknown class. The probabilities sum to one. The label $\hat y(q)=\arg\max_k p_k(q)$ gives the \emph{label map}. The unknown class needs no separate threshold.

The loss is a soft-Dice term $\mathcal{L}_{\rm Dice}$~\cite{milletari2016vnet} plus one half of a class-weighted cross-entropy,
\begin{equation}
\mathcal{L}=\mathcal{L}_{\rm Dice}-\frac{1}{2Q}\sum_q\sum_{k\in\mathcal{Y}}w_k\,y_k(q)\log p_k(q),
\label{eq:loss}
\end{equation}
with one-hot labels $y_k(q)$. Here $\mathcal{L}_{\rm Dice}$ is one minus the mean, over the foreground classes, of the ratio of $2\sum_q p_k(q)y_k(q)$ to $\sum_q p_k(q)+\sum_q y_k(q)$. The weights $w_k\propto1/\sqrt{\nu_k}$, with $\nu_k$ the voxel frequency of class $k$, counter the dominance of the background. We train with Adam at a learning rate of $0.001$, with batches of eight inputs, for $60$ epochs. We keep the epoch with the best foreground mIoU (defined in Sec.~\ref{sec:setup}) on the validation scenes. Every training scene is presented at every noise level so that one network covers the whole noise range.

The training set is augmented by mirroring: with probability one half, the input and the labels are reflected about the symmetry plane of the RU arrangement, which permutes the per-pair channels. At inference, the class probabilities of the input and of its mirror image are averaged after mapping the mirrored predictions back to the original coordinates.

For each input, BP or GL, we train five networks that differ only in the random seed.

\subsection{The unknown class}
\label{sec:openset}
We give rejection its own class and train it on examples of novel objects. This follows outlier exposure~\cite{hendrycks2019oe}, except that the examples get a class of their own instead of a flat score over the known classes. In training, the objects of the \emph{exposed} classes carry the unknown label, and the network never learns their names. The test scenes contain objects of \emph{held-out} classes, which appear in no training scene. Each held-out class is a shape relative of an exposed one, e.g., a bus for a truck, so rejection is tested on related but unseen shapes.

\subsection{Post-processing}
\label{sec:postproc}
Everything after the label map is deterministic. For each foreground class, the voxels with that label form a point cloud, which the density-based clustering method DBSCAN~\cite{ester1996dbscan} splits into instances (radius $0.4$~m, five points per core, clusters of fewer than eight voxels discarded). One oriented bounding box per instance follows by principal-component analysis (PCA): the box axes are the principal axes of the cluster, and the extent along each axis is the span between the $5$th and the $95$th percentile. A non-maximum suppression removes a box whose center lies inside a box with more voxels.

\section{Numerical Results}
\label{sec:results}

\subsection{Corpus and metrics}
\label{sec:setup}
Each scene holds six to nine objects. Each object is a fixed arrangement of boxes, cylinders, and ellipsoids of its class with randomized dimensions. It is placed on the ground at a random position and yaw, without overlap. There are six classes, i.e., the background, the known classes car, human, tree, and bench, and the unknown class. The training scenes also contain objects of nine exposed classes (van, truck, bicycle, bush, streetlight, traffic sign, trash bin, bollard, traffic cone). The test scenes contain objects of five held-out classes (bus, motorcycle, traffic light, hydrant, dog) that appear in no training scene. Measurements are synthesized using scatterers placed on object surfaces at approximately one-wavelength spacing. Each scatterer has its own directivity and fading, and their sum is the voxel coefficient of \eqref{eq:eps}. The corpus has one thousand training scenes and two hundred scenes each for validation and test. They are generated at twelve noise levels, from the no-noise case down to $-60$~dB. The \emph{example scene} in Fig.~\ref{fig:pipeline} is one fixed test scene with eight objects.

Learned metrics are the mean $\pm$ one standard error over the five networks, i.e., the spread over the training seeds with the test scenes fixed. The \emph{foreground mIoU} is the mean per-class intersection-over-union (IoU) of the label map over the known and the unknown classes. Boxes and ground-truth objects are matched one-to-one by Hungarian assignment. A box can be matched to an object only when their centers lie within $1.5$~m of each other, about the width of the point-spread function. The matching ignores the classes. A box matched to no object is a false positive. A known object counts as found when a box of its class is matched to it. The \emph{known recall} is the fraction of known objects found. A held-out object is \emph{rejected} when the box matched to it is of the unknown class. The \emph{unknown score} of an object is the mean unknown probability within $1$~m of the center of its ground-truth box. The \emph{object-level open-set AUROC} is the area under the receiver operating characteristic curve of this score, with the held-out objects as positives.

\begin{table}[t]
\centering
\caption{Learned fusion on the test set ($200$ scenes, $1063$ known and $437$ held-out objects) at $20$~dBm, and the foreground mIoU also without noise. Mean $\pm$ standard error over five networks.}
\label{tab:headline}
\scriptsize
\setlength{\tabcolsep}{1.1pt}
\begin{tabular}{@{}lccccc@{}}
\toprule
input & \begin{tabular}[c]{@{}c@{}}mIoU\\no noise\end{tabular} & \begin{tabular}[c]{@{}c@{}}mIoU\\$20$~dBm\end{tabular} & \begin{tabular}[c]{@{}c@{}}known\\recall\end{tabular} & \begin{tabular}[c]{@{}c@{}}novel\\rejected\end{tabular} & \begin{tabular}[c]{@{}c@{}}open-set\\AUROC\end{tabular}\\
\midrule
BP & \pms{0.436}{0.003} & \pms{0.428}{0.003} & \pms{0.943}{0.007} & \pms{0.776}{0.017} & \pms{0.939}{0.007}\\
GL & \pms{0.578}{0.003} & \pms{0.524}{0.004} & \pms{0.975}{0.002} & \pms{0.848}{0.009} & \pms{0.974}{0.002}\\
\bottomrule
\end{tabular}
\end{table}

\subsection{Noise sweep and novel objects}
\label{sec:ressweep}
\begin{figure}[t]\centering
\includegraphics[width=0.92\columnwidth]{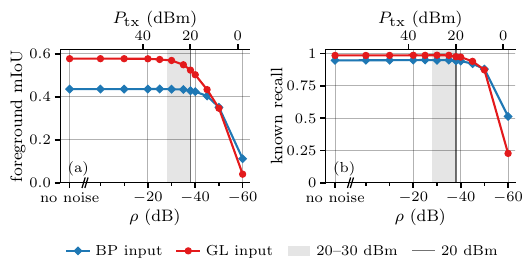}
\caption{Learned fusion of the BP and of the GL per-pair images versus $\rho$ and the transmit power per RU, mean $\pm$ one standard error over five networks, realistic band shaded. (a) Foreground mIoU. (b) Known recall.}
\label{fig:sweep}
\end{figure}

Table~\ref{tab:headline} gives the learned fusion with and without noise. Fig.~\ref{fig:sweep} follows its foreground mIoU and its known recall over the sweep. Inside the realistic band ($20$--$30$~dBm), GL is the better input. It loses about a tenth of its mIoU from the no-noise case to $20$~dBm. Below the band, GL falls steadily and meets BP at about $8$~dBm, whereas BP loses less than a tenth down to $13$~dBm. The known recall changes less: inside the band, GL finds nearly every known object with its class, and below it both inputs decline slowly.

Boxes of any class are matched to $99\%$ of the known objects, and the GL network rejects most held-out objects, whose classes it never saw, as unknown (Table~\ref{tab:headline}). It misclassifies about $13\%$ of the held-out objects as known classes and fails to detect another $2\%$. Since the held-out classes are related in shape to the exposed classes, these results demonstrate rejection of related but unseen object classes only.

\subsection{Learned versus naive fusion}
\label{sec:resfusion}
For a comparison with the same post-processing, the \emph{classical detector} applies the clustering and box fitting of Sec.~\ref{sec:postproc} to the naive fusion \eqref{eq:naivefusion} above a threshold, and also to the product of the normalized per-pair images, a non-coherent fusion that keeps a voxel only where most pairs see it. The threshold is chosen per scene so that the voxel IoU with the object voxels is largest. This needs the ground truth and favors the classical detector. Neither fusion carries a class, so both detectors are scored without classes, on all objects (Table~\ref{tab:controls}). The table lists, for each detector, the recall, the false positives (FP) per scene, the 3-D box IoU of the matched boxes with, in parentheses, the recall at a box IoU of at least one quarter (R$_{0.25}$), the center error in m, and the yaw error in degrees (modulo $180^\circ$, on objects whose footprint sides differ by more than $0.3$~m). Standard errors below $0.005$ (IoU), $0.01$ (R$_{0.25}$), and $0.02$ (center) are omitted. At $20$~dBm, the classical detector on the mean misses a quarter of the objects and adds more than two false boxes per scene, even at this threshold. The product removes most false boxes and finds $87\%$ of the objects, because the GL images are zero on most empty voxels. On the BP images, which are never zero, it changes nothing. Without noise, the recall on the mean rises only to $0.77$, so the gap comes from the detector, not from the noise. 

On the GL images, the learned boxes overlap their objects almost twice as much as the classical boxes, with either fusion, and their center and yaw errors are a quarter to a third of the classical values. A match that also requires a box IoU of at least one quarter widens the gap (R$_{0.25}$).

Keeping the per-pair images as separate channels has little effect on recall but reduces the false boxes and improves the boxes and the labels. A U-Net trained in the same way on the plain mean of the six per-pair GL images (one input channel, without the normalization of \eqref{eq:naivefusion}) finds $99\%$ of the objects, as the six-channel network does. It adds more false boxes, $0.25$ per scene against $0.16$, and it fits slightly worse boxes (Table~\ref{tab:controls}).

The mean-input network also finds fewer known objects with their class, rejects fewer novel objects, and reaches a foreground mIoU of $0.492\pm0.002$ against $0.524\pm0.004$.

\begin{table}[t]
\centering
\caption{Learned fusion (six channels, or the one-channel mean input) against the classical detector on the thresholded mean \eqref{eq:naivefusion} or product of the per-pair images, $200$ test scenes at $20$~dBm. Columns as defined in Sec.~\ref{sec:resfusion}. Mean $\pm$ standard error over five networks, or over scenes for the classical detector.}
\label{tab:controls}
\scriptsize
\setlength{\tabcolsep}{0.9pt}
\begin{tabular}{@{}lccccc@{}}
\toprule
detector & recall & FP & IoU (R$_{0.25}$) & center & yaw\\
\midrule
GL learned & \pms{0.991}{0.001} & \pms{0.16}{0.02} & $0.511$ ($0.95$) & $0.129$ & \pms{5.77}{0.04}\\
GL learned, 1 ch. & \pms{0.988}{0.000} & \pms{0.25}{0.03} & $0.493$ ($0.93$) & $0.138$ & \pms{7.05}{0.17}\\
GL mean & \pms{0.751}{0.011} & \pms{2.27}{0.13} & $0.286$ ($0.38$) & $0.491$ & \pms{15.7}{0.7}\\
GL product & \pms{0.870}{0.009} & \pms{0.39}{0.04} & $0.290$ ($0.54$) & $0.426$ & \pms{16.0}{0.7}\\
BP learned & \pms{0.980}{0.002} & \pms{0.29}{0.01} & $0.465$ ($0.90$) & $0.152$ & \pms{9.83}{0.20}\\
BP mean & \pms{0.437}{0.011} & \pms{0.005}{0.005} & $0.274$ ($0.27$) & $0.362$ & \pms{21.2}{1.1}\\
\bottomrule
\end{tabular}
\end{table}

On noise alone, i.e., an empty scene, the five networks label no voxel as a known class and produce two unknown-class false boxes in all $250$ runs on the first $50$ test scenes.

\section{Measured Proof of Concept}
\label{sec:measured}
\begin{figure}[t]\centering
\includegraphics[width=\columnwidth]{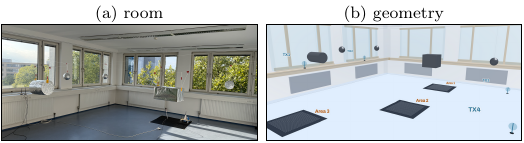}
\caption{The measured setup. (a) The office room with the five foil objects hung from lines, the transmit antennas on the window ledge and the floor, and the rover on one receive grid. (b) The geometry as drawn by the online demo~\cite{rfidemo2026}: the transmitters TX1--TX4 and the three receive grids.}
\label{fig:setup}
\end{figure}

We also tested the learned against the naive fusion on measurements in an office room (Fig.~\ref{fig:setup}). The test asks whether a fusion trained on simulated data transfers to measured radio images. Four transmit antennas stood at fixed positions, two on the window ledge at a height of about $1$~m and two on the floor. A rover moved one receive antenna over three square grids on the floor, $32\times32$ stops at a pitch of $25$~mm each, i.e., a synthetic receive aperture of $0.775$~m side at a height of $0.21$~m. At each stop, a vector network analyzer swept $501$ tones over $5$--$6$~GHz for each transmitter. Each transmitter and each grid form one of twelve bistatic links. An interactive view of the setup, the scenes, and the reconstructions is online~\cite{rfidemo2026}.

The measured system differs from the model of Sec.~\ref{sec:model} in four ways. (i) Each transmitter is a single antenna, and each receive array is a synthetic UPA lying horizontally on the floor, formed by one antenna moved over a grid. (ii) The signal is wideband, which gives each link a delay resolution of $15$~cm, whereas the model uses one subcarrier. (iii) All links share the phase reference of the analyzer. Neither fusion uses it. (iv) There is one measurement per link, i.e., $L=1$.%

The room reflects far more than the objects: its echoes are $40$ to $60$~dB stronger than the echo of a foil sphere. Every link was therefore measured twice, once with the objects and once with the empty room, and the per-link image is formed from the difference $\mathbf{y}-\mathbf{y}^{\rm empty}$ of the two measurements. Before the subtraction, the empty-room measurement is aligned to the scene by one path-length constant and one gain per link, both read from the direct path between the antennas, and the direct path itself is removed by its delay. The difference of each link is imaged by BP on a grid of $5$~cm voxels over a volume of $5.3\times4.2\times1.2$~m that contains the objects. The strength of a link is the squared magnitude of this single image. The naive fusion \eqref{eq:naivefusion} then runs over the twelve link images, with the 99th percentile of each link and the mean taken over the voxels that the link sees.

The learned fusion averages two 3-D U-Nets of the type of Sec.~\ref{sec:seg} that differ in width. They take the twelve link images as input channels and label each voxel as background, sphere, box, or cylinder. There is no unknown class, since the scenes contain no other objects. Three details differ from Sec.~\ref{sec:seg}: the input is standardized per link over the voxels that the link sees and carries three coordinate channels, the class probabilities are averaged over the full input and the twelve inputs with one link removed, and the objects are the connected regions (blobs) of the label map instead of the boxes of Sec.~\ref{sec:postproc}. The networks were trained only on simulated copies of the room, $2560$ for training and $320$ for validation, generated using a ray tracer calibrated against empty-room measurements, with object echoes from physical optics and the residual clutter, i.e., what the subtraction leaves of the room, drawn from the measured empty runs.

The classical detector thresholds the naive fusion of the same twelve images and cuts it into blobs. Its threshold, the merging of fragments, and the minimum blob size were chosen on the simulated validation rooms as the setting with the best F1 score: a threshold $5.25$~dB below the peak, fragments within $0.4$~m merged, and blobs of at least $32$ voxels. Both detectors are matched one-to-one to the plan positions within $0.5$~m horizontally.

\begin{figure}[t]\centering
\includegraphics[width=\columnwidth]{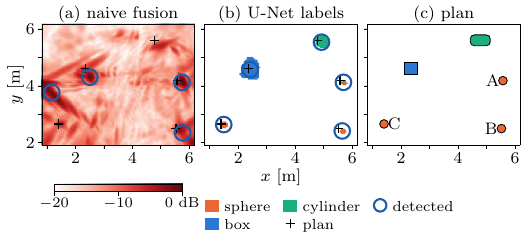}
\caption{The measured five-object scene from above. (a) Naive fusion \eqref{eq:naivefusion} of the twelve link images, maximum over the height, in dB relative to its peak, with the detections of the classical detector (circles) and the plan positions (crosses). (b) Label map of the learned fusion and its objects (circles). (c) Plan of the objects. In every measured reconstruction, the objects lie about $0.1$~m from their plan positions.}
\label{fig:measured}
\end{figure}

In the scene with five foil objects, i.e., three spheres, a box, and a cylinder, the learned fusion finds all five with the right class and no false object (Fig.~\ref{fig:measured}). The classical detector finds three and adds one false blob. No threshold or blob rule finds all five without a false blob, even when chosen on this scene. In a second scene with a single sphere, which was used to set the clutter level of the training rooms, both detectors find the sphere, and the learned fusion adds two false objects.
On $320$ simulated test rooms, under the same match, the learned fusion finds $90\%$ of the objects with $0.05$ false objects per room. The classical detector finds $39\%$ with more than two false objects per room.

\section{Conclusion}
\label{sec:concl}
We have considered 3-D semantic object identification in an ISAC network whose RUs share no phase reference and whose reflectivity is anisotropic. Each Tx-Rx pair is imaged alone, and a 3-D U-Net fuses the per-pair images. The merit is in this system rather than in any single step. At $20$~dBm per RU, the learned fusion finds almost every object with its class. Most of its gain over a threshold on the mean or the product of the per-pair images comes from the learned detector, and the separate channels add the rest. On measurements in an office room, networks trained on simulated copies of the room find all five objects of a scene not used in training, with their classes and no false object, where the classical detector finds three and adds one. We note that the simulation assumes a single-bounce (Born) model, a Lambert-like directivity, no clutter, independent rounds, and one geometry of three RUs. Future work includes clutter, scatterers outside the FoV, several subcarriers for delay resolution, and wavelet priors.

\end{document}